\documentclass[prd,floatfix,onecolumn,amsmath,amssymb]{revtex4-1}
\usepackage{graphicx,color,dcolumn,booktabs,bm}
\usepackage{subfigure}
\usepackage{amssymb}
\usepackage{longtable}
\usepackage{indentfirst}
\usepackage{epsfig,gensymb,siunitx}
\usepackage{epstopdf}   
\usepackage{slashed}  
\usepackage{cases}
\usepackage[pdfpages]{xcolor}
\definecolor{maroon}{RGB}{139,25,150}
\usepackage{multirow}
\usepackage{float}
\usepackage{pgf}
\usepackage{physics}
\usepackage[colorlinks, citecolor=blue,anchorcolor=red,menucolor=red, linkcolor=red,filecolor=red,runcolor=red,urlcolor=blue,frenchlinks=red, urlcolor=blue]{hyperref}

\usepackage{tikz}
\usetikzlibrary{decorations.pathmorphing}

\begin{document}

	\preprint{}
	
\title{\color{maroon}{Pion tomography from generalized parton distributions}}

	\author{The MMGPDs Collaboration:\\
	Muhammad Goharipour$^{1}$}
\email{mugohari@cern.ch}
\email{mgoharipour@dogus.edu.tr}
\thanks{Corresponding author}
	
\author{Behnam Falahi$^{2}$}

\author{Fatemeh Irani$^{2}$}

\author{Sorush Sanei$^{2}$}

\author{K.~Azizi$^{1,2}$}


\affiliation{
$^{1}$Department of Physics, Faculty of Engineering and Natural Sciences, Dogus University, Dudullu-\"{U}mraniye, 34775 Istanbul, T\"urkiye\\
$^{2}$Department of Physics, University of Tehran, North Karegar Avenue, Tehran 14395-547, Iran }

\date{\today}

\begin{abstract}

We investigate the transverse spatial structure of the pion using the valence-quark generalized parton distributions (GPDs) at zero-skewness extracted by the MMGPDs Collaboration from a comprehensive analysis of spacelike pion electromagnetic form factor data. In particular, we determine the impact-parameter-dependent (IPD) GPDs, construct tomographic maps of the pion and calculate its mean-square impact parameter and charge radius. Our results show a considerable correlation between the longitudinal momentum fraction $ x $ and the transverse spatial distribution of valence quarks. The results obtained for the mean-square impact parameter exhibits the increasing localization of high-momentum quarks near the pion's transverse center of momentum. A central feature of this work is a comprehensive and systematic comparison of pion tomography across a wide range of phenomenological and theoretical approaches. In particular, we examine the similarities and differences among existing determinations of the pion GPDs, IPD distributions, and mean-square impact parameter and investigate the sensitivity of the inferred transverse structure to the underlying theoretical assumptions and parametrizations. Our result obtained for the pion charge radius, $ r_\pi=0.661\pm0.015~\mathrm{fm} $, is in excellent agreement with the Particle Data Group value. We provide also an extensive comparison with experimental measurements, phenomenological extractions and theoretical predictions. The present study provides a data-constrained tomographic picture of the pion and a comprehensive benchmark for assessing current descriptions of its internal structure.

\end{abstract}

\maketitle

\section{Introduction}\label{sec:one} 

For decades, pion has played an in important role in both nuclear and particle physics~\cite{Drechsel:2007sq,Horn:2016rip,Roberts:2021nhw}. Despite its fundamental importance, as the lightest hadron, its internal structure provides an important window onto the dynamics of quarks and gluons in quantum chromodynamics (QCD)~\cite{Brambilla:2014jmp} and continues to attract intense theoretical and experimental interest~\cite{Aguilar:2019teb,Goncalves:2025aay,Xu:2026mds,Guo:2026swz}. In fact, understanding how its constituents are distributed in both longitudinal momentum and transverse position is essential for a complete picture of confinement and chiral symmetry breaking in QCD.

Traditionally, basic information about hadron structure has been obtained from parton distribution functions (PDFs) and form factors (FFs). PDFs provide one-dimensional momentum-space information by describing the distribution of partons carrying a longitudinal momentum fraction $x$ of the parent hadron at a given energy scale $ \mu $, with transverse degrees of freedom integrated out~\cite{Ethier:2020way}. On the other hand, electromagnetic FFs (EMFFs) provide access to the charge distribution in the transverse plane~\cite{Pacetti:2014jai}. 
However, neither PDFs nor FFs alone resolve the correlation between the longitudinal momentum and transverse position of partons, which is essential to realize the full three-dimensional structure of the hadron. 
In recent years, the determination of pion PDFs has attracted considerable interest. These distributions have been investigated through global analyses of relevant experimental data~\cite{Barry:2018ort,Novikov:2020snp,Han:2020vjp,Barry:2021osv,Cao:2021aci,Kotz:2023pbu,Pasquini:2023aaf,Han:2024yzj,Kotz:2025lio,Barry:2025wjx,Good:2025nny,Yang:2026hmo}, including pion-induced Drell--Yan production and leading-neutron electroproduction, as well as through theoretical approaches based on hadronic models and QCD~\cite{Shi:2018mcb,Bednar:2018mtf,Lan:2019rba,Cui:2022bxn,Hutauruk:2022zju,Liu:2023yuj,Lan:2024ais,Chen:2024dhz,Bopsin:2025vhz,Kaur:2025gyr,Maerovitz:2025txk,Dwibedi:2025vhr,Shi:2026hqq,P:2026crg,Cai:2026pbf,Lan:2026czc} and lattice QCD calculations~\cite{Sufian:2019bol,Joo:2019bzr,Izubuchi:2019lyk,Gao:2020ito,Fan:2021bcr,Karthik:2021qwz,Hutauruk:2023ccw,Good:2023ecp,Francis:2025rya,Miller:2025wgr,Lin:2025hka,Miller:2026hza,Alexandrou:2026nsl,Ridwan:2026eoh,Good:2026mlh}. However, despite substantial progress, pion PDFs remain less well-constrained than proton PDFs, largely because stable pion targets are unavailable.

Unlike PDFs, which depend on the factorization scale and scheme, EMFFs are observable quantities that can be extracted from experimental measurements. A very important point is that the two-dimensional Fourier transform of the spacelike EFFs of hadron yields its transverse charge density which provides spatial information complementary to the longitudinal momentum structure encoded in PDFs.
In the case of pion, the spacelike FF has been extracted from pion electroproduction processes such as $ep \rightarrow e'\pi^+n$~\cite{Brown:1973wr,Ackermann:1977rp,Bebek:1977pe,Brauel:1979zk,JeffersonLabFpi:2000nlc,JeffersonLab:2008jve} and measured through elastic pion--electron scattering~\cite{Adylov:1977kj,Dally:1981ur,Dally:1982zk,NA7:1986vav}.
In the timelike region, pion FF can be extracted from measurements of $e^+e^- \rightarrow \pi^+\pi^-$ annihilation~\cite{CMD-2:2001ski,Achasov:2006vp}. In recent years, a broad range of theoretical and phenomenological studies has also investigated the pion EMFF using different approaches~\cite{Gao:2021xsm,Xu:2023izo,Yao:2024drm,Leao:2024agy,Puhan:2025pfs,Arifi:2024tix,Miramontes:2025vzb,Deng:2026suw,Simula:2023ujs,Kirk:2024oyl,RuizArriola:2024gwb,Herren:2026xfq,Wang:2020nbf,Chai:2022srx,Li:2022mlg,Chen:2023byr,Ding:2024lfj,Ji:2024iak,Wang:2025irh,Ayala:2025wuu,Petrellis:2026vtl,Lee:2026euq}. However, the FF integrates over the longitudinal momentum fractions of the constituents and therefore does not resolve how their transverse spatial distribution varies with $x$.

Hadron tomography seeks to obtain the correlation between the longitudinal momentum carried by a parton and its transverse position inside the hadron. This extends our understanding beyond the information contained in ordinary PDFs and FFs~\cite{Burkardt:2000za,Burkardt:2002hr,Diehl:2003ny,Belitsky:2005qn,Kumano:2017lhr,Kaur:2020vkq,Diehl:2023nmm,Boer:2025ixc}. A unified framework for hadron tomography is provided by generalized parton distributions (GPDs)~\cite{Diehl:2003ny,Belitsky:2005qn} and transverse momentum dependent distributions (TMDs)~\cite{Boussarie:2023izj}, which encode transverse spatial and transverse momentum information, respectively. In addition to $x$ and the factorization scale $\mu$, GPDs depend on the skewness $\xi$, which characterizes the longitudinal momentum transfer, and the invariant momentum transfer squared $t$. In the forward limit ($\xi=0$, $t=0$), they reduce to the corresponding PDFs, while their first moments in $x$ gives the quark contribution to the EFFs. Therefore, GPDs connect longitudinal parton distributions with elastic observables and provide information about correlations between longitudinal momentum and transverse position. As a special case, at zero skewness, the momentum transfer is purely transverse, and a two-dimensional Fourier transform of GPDs leads to the impact-parameter dependent distributions. These distributions describe the transverse position of partons relative to the hadron's transverse center of momentum at a given longitudinal momentum fraction. In recent years, significant theoretical and phenomenological efforts have been devoted to determining pion GPDs~\cite{Mezrag:2014jka,Kaur:2018ewq,Zhang:2021uak,Raya:2021zrz,Shi:2020pqe,Son:2024uet,Nasibova:2025wnw,Puhan:2025ibn,Raya:2026gwg,Xu:2023bwv,Lin:2023gxz,Ding:2024saz,Lan:2025qio,Zhang:2025xtn,Puhan:2026pkz,Fanelli:2016aqc,Chen:2019lcm,Zhang:2021shm,Chavez:2021llq,Luan:2024dvc,Nematollahi:2024wrj,Gao:2025inf,Liu:2025mbl,Almeida-Zamora:2026qnj,Puhan:2026grc,Chandra:2026smf,Chandra:2026tzu,A:2026jgs,Puhan:2026fma}.

In contrast to the transverse spatial information accessible through GPDs, TMDs describe the transverse momentum $\boldsymbol{k}_\perp$ of partons relative to the parent hadron. To be more price, they map the simultaneous 3D distribution of partons in 3D momentum space (combining $x$ with $\boldsymbol{k}_\perp$). In recent years, the Pion-induced Drell-Yan measurements differential in the transverse momentum of the lepton pair have enabled phenomenological extractions of pion TMDs besides the investigations based on theoretical approaches~\cite{Lan:2025qio,Zhang:2025xtn,Bacchetta:2016wby,Bacchetta:2017vzh,Cerutti:2022lmb,Kou:2023ady,Zhu:2023lst,Kaur:2024wze,Bollweg:2025iol,Bollweg:2025iol,Rossi:2025pwh,Chang:2026rft} (see Ref.~\cite{Prokudin:2026tsf} for a review).
Note that an even more general description is provided by generalized TMDs (GTMDs), which retain information about both the parton transverse momentum and the momentum transfer to the hadron~\cite{Kaur:2019kpi,Zhang:2020ecj,Puhan:2025kzz,Ding:2025zcc}. However, at the correlator level, appropriate projections of GTMDs can lead to GPDs and TMDs.
 
In a recent study by the MMGPDs Collaboration~\cite{Goharipour:2025zsw}, we extracted the valence pion GPDs at zero skewness through a comprehensive phenomenological analysis of all available spacelike pion EMFF data. The analysis employed a flexible GPD ansatz constructed from three modern sets of pion PDFs, namely xFitter~\cite{Novikov:2020snp}, JAM21~\cite{Barry:2021osv}, and MAP23~\cite{Pasquini:2023aaf}, as forward inputs, while the $t$ dependence was governed by a phenomenological profile function whose parameters were fitted to the FF data. The resulting GPDs provide a data-constrained foundation for a quantitative investigation of pion tomography. In the present work, we employ the GPDs obtained using the MAP23 pion PDFs, corresponding to Set 3 of Ref.~\cite{Goharipour:2025zsw}, which yielded the lowest $\chi^2$ among the three analyses. Using this set, we calculate the impact-parameter-dependent distributions $q_v(x,\boldsymbol{b}_\perp)$, determine the $x$-dependent mean-square impact parameter $\langle \boldsymbol{b}_\perp^2\rangle(x)$, and extract the pion charge radius. Wherever possible we compare our results with the corresponding ones obtained from other theoretical and phenomenological studies. 

\section{Pion GPDs at zero skewness}\label{sec:two}  

In this section, we briefly summarize the zero-skewness pion GPDs extracted by the MMGPDs Collaboration~\cite{Goharipour:2025zsw}, which provide the input for the present tomographic study. Then, we compare their determination with results from other studies at several values of $t$. At the fixed factorization scale $\mu^2=4~\mathrm{GeV}^2$, the valence pion GPD was parametrized as
\begin{equation}
H_v^q(x,\mu^2,t) = {\cal F}_v^{\pi}(x,\mu^2)\exp\!\left[t f_v^q(x)\right]\,,
\label{eq:Eq1}
\end{equation}
where zero skewness is understood throughout this section, ${\cal F}_v^{\pi}(x,\mu^2)$ denotes the valence pion PDF of flavour $q$, and the profile function takes the form
\begin{equation}
f_v(x) = \alpha'(1-x)^3\ln\frac{1}{x} + B(1-x)^3 +A x(1-x)^2\,.
\label{eq:Eq2}
\end{equation}
Note that in the forward limit ($t \to 0$), the GPD reduces directly to the standard valence PDF of the pion. 

Following the charge-symmetry assumption commonly adopted in pion PDF analyses, the positive valence distributions of the two constituents were taken to be equal, $\bar u_v^{\pi^-}=d_v^{\pi^-}$, or equivalently $u_v^{\pi^+}=\bar d_v^{\pi^+}$. In addition, a common profile function, $f_v^q(x)=f_v(x)$, was assumed for these constituents. Its parameters were constrained by a global analysis of 141 spacelike pion EMFF measurements through the sum rule
\begin{equation}
F_\pi(t) = \sum_q e_q \, \int_{0}^1 dx \, H_v^q(x,\mu^2,t) \,,
\label{eq:Eq3}
\end{equation}
where $e_q$ is the quark electric charge in units of the positron charge. Note that $F_\pi$ denotes the $\pi^+$ form factor normalized by $F_\pi(0)=1$ and the signed valence combination $H_v^q=H^q-H^{\bar q}$ accounts for the antiquark contribution.

Three modern pion PDF sets, namely xFitter~\cite{Novikov:2020snp}, JAM21~\cite{Barry:2021osv}, and MAP23~\cite{Pasquini:2023aaf}, were used as alternative forward inputs. All three analyses led to a satisfactory description of the data, with only a mild dependence of the extracted GPDs on the input PDF set. Among them, the MAP23 set led to the lowest overall $\chi^2$ per degree of freedom and was therefore selected as final GPD set.
A parametrization scan showed that varying only $\alpha'$ and $A$ in Eq.~(\ref{eq:Eq2}), with $B=0$, was sufficient to obtain a satisfactory fit.
We use the MAP23-based determination, denoted Set~3 in Ref.~\cite{Goharipour:2025zsw} throughout the present study and label the corresponding results as MMGPDs. Note that, for a positive profile and spacelike momentum transfer, the magnitude of the GPD decreases with increasing $|t|$ at fixed $x$. The suppression is stronger where $f_v(x)$ is larger. Therefore, comparing the distributions at several momentum transfers probes both their forward inputs and the correlations between longitudinal momentum and transverse position.

\begin{figure}[!tb]
    \centering
\includegraphics[scale=0.72]{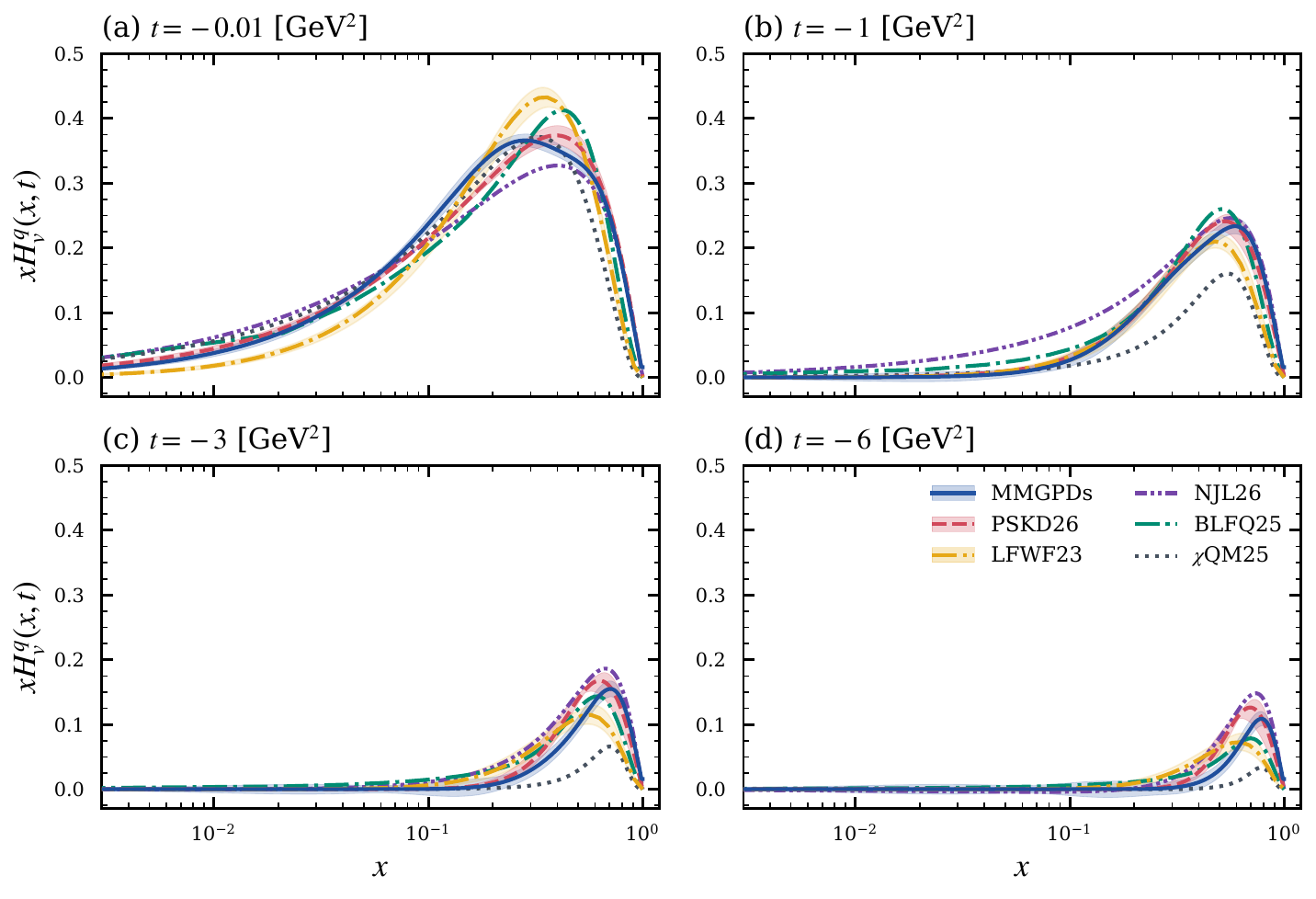}   
\caption{Comparison of the $x$-weighted valence pion GPD, $xH_v^q(x,t)$, at zero skewness and $\mu^2=4~\mathrm{GeV}^2$ from the MAP23-based MMGPDs determination~\cite{Goharipour:2025zsw} with PSKD26~\cite{Puhan:2026pkz}, LFWF23~\cite{Xu:2023bwv}, NJL26~\cite{Chandra:2026tzu}, BLFQ25~\cite{Lan:2025qio}, and $ \chi $QM25~\cite{Nematollahi:2024wrj} results. Panels (a)--(d) correspond to $t=-0.01$, $-1$, $-3$, and $-6~\mathrm{GeV}^2$, respectively.}
\label{fig:Pion_GPDs}
\end{figure}

In Fig.~\ref{fig:Pion_GPDs}, we compare the $x$-weighted valence pion GPD, $xH_v^q(x,\mu^2,t)$, at zero skewness and $\mu^2=4~\mathrm{GeV}^2$, obtained from MMGPDs analysis~\cite{Goharipour:2025zsw}, with the corresponding ones from five other theoretical and phenomenological approaches at $t=-0.01$, $-1$, $-3$, and $-6~\mathrm{GeV}^2$. The curve labeled PSKD26 denotes the phenomenological results of Puhan \textit{et al.}~\cite{Puhan:2026pkz}, obtained by combining pion PDFs with a fit to experimental and lattice-QCD EMFF data. LFWF23 corresponds to the empirical GPD analysis of Xu \textit{et al.}~\cite{Xu:2023bwv}. The NJL26 results of Chandra \textit{et al.}~\cite{Chandra:2026tzu} are based on the covariant Nambu--Jona-Lasinio (NJL) model, employing proper-time regularization. The BLFQ25 results of Lan \textit{et al.}~\cite{Lan:2025qio} are based on the diagonalization of a light-front QCD Hamiltonian, including both $q\bar q$ and $q\bar q g$ Fock sectors. Finally, $ \chi $QM25 represents the results of Nematollahi and Azizi~\cite{Nematollahi:2024wrj}, obtained using a light-front overlap ansatz with valence PDFs from a modified chiral quark model (CQM).
It should also be noted that only MMGPDs, PSKD26, and LFWF23 present uncertainties for their distributions. Moreover,  the band associated with MMGPDs results represent the combined uncertainties originating from the input PDFs and the fitted parameters of the profile function, added in quadrature.

At $t=-0.01~\mathrm{GeV}^2$, the MMGPDs result closely approaches its forward limit, $xq_v(x,\mu^2)$, over most of the considered $x$ range. The peak heights of MMGPDs and PSKD26 are comparable, although the MMGPDs peak is located at a slightly smaller value of $x$. The LFWF23 and BLFQ25 results exhibit a higher maximum, while NJL26 yields a lower and broader peak. The LQSR peak is comparable in height to that of MMGPDs but exhibits a steeper falloff at large $x$. Although the LFWF23 distribution exhibits the highest peak among the considered distributions at very small $|t|$, it undergoes significant suppression with increasing $|t|$. A similar trend is observed for the BLFQ25 distribution. The LQSR25 distribution exhibits the strongest suppression as $|t|$ increases, whereas the NJL26 distribution shows a comparatively weaker dependence on $|t|$ so that it maintains relatively larger magnitudes at $t=-3$ and $t=-6~\mathrm{GeV}^2$. 
Overall, the comparison shows that the MMGPDs results exhibit good agreement with those obtained from the other theoretical and phenomenological approaches. However, since valence pion GPDs provide the necessary input for impact-parameter-space tomography discussed in the following section, the observed differences may, in turn, lead to different descriptions of the pion's internal structure and electromagnetic properties. In this regard, a smooth, data-driven extraction of the zero-skewness valence pion GPDs, such as that provided by MMGPDs, can offer valuable insights into these properties.

\section{Pion tomography}\label{sec:three} 

After studying the momentum-transfer dependence of the pion valence-quark GPDs at zero skewness, we now consider their representation in impact-parameter space which admits a probabilistic interpretation in terms of the joint distribution of longitudinal momentum and transverse spatial position of partons~\cite{Burkardt:2000za,Burkardt:2002hr,Diehl:2002he}. This framework helps us to investigate the transverse spatial structure of the pion and has been employed in various theoretical and phenomenological studies~\cite{Dalley:2003aj,Broniowski:2003rp,Lan:2025qio,Xu:2023bwv,Puhan:2026pkz,Kaur:2018ewq,Kaur:2025gyr,Zhang:2021mtn,Zhang:2021uak,Zhang:2025xtn,Lin:2023gxz,Raya:2021zrz,Mezrag:2014jka,Ding:2024saz,Wang:2025usl}. By performing a two-dimensional Fourier transform of the zero-skewness GPDs with respect to the transverse momentum transfer $t = -\mathbf{\Delta}_\perp^2$, one obtains the impact-parameter-dependent (IPD) GPDs. For the valence pion IPD GPDs with zero skewness we would have
\begin{equation}
\label{eq:Eq4}
q_v^\pi(x,\mu^2,\boldsymbol{b}_{\perp}) =
\int \frac{d^2\boldsymbol{\Delta}_{\perp}}{(2\pi)^2}
\,e^{-i\boldsymbol{b}_{\perp}\cdot\boldsymbol{\Delta}_{\perp}}
H_v^\pi\left(x,\mu^2,-\boldsymbol{\Delta}_{\perp}^{\,2}\right)\,,
\end{equation}
where $\boldsymbol{b}_{\perp}$ denotes the transverse position of the active quark inside the pion relative to the transverse center of momentum of the pion. It should also be noted that $\boldsymbol{b}_{\perp}$ does not represent the transverse separation between the active parton and an individual spectator. Rather, it should be considered as a measure of the displacement of the active parton. Taken together, $q_v^\pi(x,\mu^2,b_{\perp})$ simply characterizes the density of valence quarks carrying a longitudinal momentum fraction $x$ at scale $ \mu^2 $ and at a transverse distance $b_{\perp}$ from the pion's center of momentum.

Considering the spin-zero nature of the pion and the rotational symmetry in the transverse plane, the unpolarized IPD distribution depends only on the magnitude of the impact parameter, $b_{\perp}=|\boldsymbol{b}_{\perp}|$. Therefore, performing the angular integration in Eq.~(\ref{eq:Eq4}) leads to the Fourier--Bessel representation
\begin{equation}
\label{eq:Eq5}
q_v^\pi(x,\mu^2, b_{\perp}) = \frac{1}{2\pi} \int_0^\infty d\Delta_{\perp}\,
\Delta_{\perp} J_0(b_{\perp}\Delta_{\perp})\, H_v^\pi(x,\mu^2,-\Delta_{\perp}^{2})\,,
\end{equation}
where $J_0$ is the zeroth-order Bessel function of the first kind and $\Delta_{\perp}=|\boldsymbol{\Delta}_{\perp}|$. Moreover, integrating the IPD GPDs over the entire transverse plane recovers the corresponding collinear valence-quark PDF,
\begin{equation}
\label{eq:Eq6}
\begin{aligned}
\int d^2\boldsymbol{b}_{\perp}\, q_v^\pi(x,\mu^2,b_{\perp})
&= 2\pi\int_0^\infty db_{\perp}\, b_{\perp}\,q_v^\pi(x,\mu^2,b_{\perp})\\
&= H_v^\pi(x,\mu^2,t=0,\xi=0)\\
&= {\cal F}_v^{\pi}(x,\mu^2)\,.
\end{aligned}
\end{equation} 

As mentioned before, the MMGPDs used the ansatz~(\ref{eq:Eq1}) to parametrize the zero-skewness pion valence GPDs in which the profile function $f_v^q(x)$ governs the correlation between the longitudinal momentum fraction and the transverse spatial structure of the pion. Substituting Eq.~(\ref{eq:Eq1}) into Eq.~(\ref{eq:Eq5}), the Fourier--Bessel integral can be evaluated analytically as below
\begin{equation}
\label{eq:Eq7}
q_v^\pi(x,\mu^2,b_{\perp}) = \frac{{\cal F}_v^\pi(x,\mu^2)}{4\pi f_v^q(x)}
\exp\left[-\frac{b_{\perp}^{2}}{4 f_v^q(x)}\right]\,.
\end{equation}
One can deduct from Eq.~(\ref{eq:Eq7}) that the exponential momentum-transfer dependence of the GPD leads to a Gaussian distribution in impact-parameter space, whose transverse width is entirely determined by the profile function $f_v^q(x)$.

To quantify the dependence of the transverse spatial extent of the pion on the longitudinal momentum carried by the active quark, one can consider the $x$-dependent mean-square impact parameter, $\langle b_{\perp}^{2}\rangle_x$ which is defined as the normalized second moment of the impact-parameter distribution,
\begin{equation}
\label{eq:Eq8}
\langle b_{\perp}^{2}\rangle_x = \frac{\displaystyle\int d^2\boldsymbol{b}_{\perp}\, b_{\perp}^{2}\, q_v^\pi(x,\mu^2,b_{\perp})}{\displaystyle\int d^2\boldsymbol{b}_{\perp}\, q_v^\pi(x,\mu^2,b_{\perp})}\,,
\end{equation}
or the corresponding root mean squared (RMS) transverse impact parameter
$ b_{\mathrm{rms}}(x) \equiv \sqrt{\langle b_\perp^2\rangle_x} $.
This quantity can also be expressed in terms of the logarithmic derivative of the zero-skewness GPD with respect to the invariant momentum transfer in the forward limit,
\begin{equation}
\label{eq:Eq9}
\langle b_{\perp}^{2}\rangle_x = 4\left. \frac{\partial}{\partial t}
\ln H_v^\pi(x,\mu^2,t) \right|_{t=0} =
\frac{4}{H_v^\pi(x,\mu^2,0)} \left. \frac{\partial H_v^\pi(x,\mu^2,t)}{\partial t} \right|_{t=0}\,.
\end{equation}
An intersecting result is that for the exponential parametrization of Eq.~(\ref{eq:Eq1}), this relation reduces to $\langle b_{\perp}^{2}\rangle_x=4 f_v^q(x)$ which establishes a direct connection between the momentum-transfer dependence of the GPD and the transverse spatial extent of the valence-quark distribution. To be more precise, as $ x $ approaches unity, the active quark carries nearly all of the pion's longitudinal momentum and its transverse position gets closer to the transverse center of momentum. As a consequence, the transverse spatial extent of the distribution is expected to decrease in the large-$x$ region.

In the following, we present our numerical results for IPD GPDs $q_v^\pi(x,\mu^2,b_{\perp})$ employing the MAP23-based GPDs obtained from the MMGPDs analysis, as two-dimensional tomographic maps in both $(x,b_{\perp})$ and $ (b_x,b_y) $ planes as well as one-dimensional distributions at selected values of the impact parameter, namely, $b_{\perp}=0.01$, $0.2$, $0.4$, and $0.6~\mathrm{fm}$. We also present the corresponding results for $\langle b_{\perp}^{2}\rangle_x$ and compare our predictions with available results from other theoretical and phenomenological studies.

\begin{figure}[!tb]
    \centering
\includegraphics[scale=0.72]{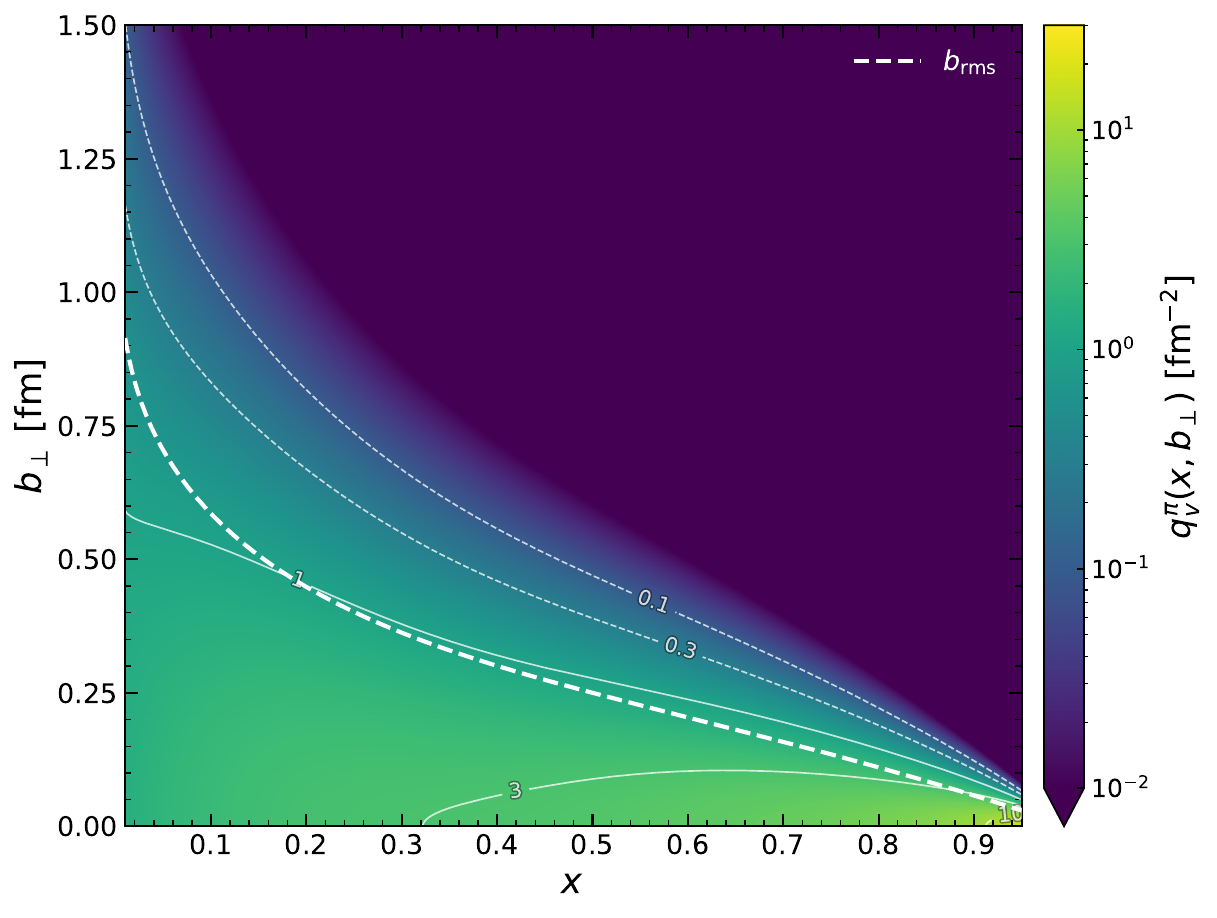}   
\caption{Two-dimensional representation of the IPD GPDs of the pion, $q_v^\pi(x,b_{\perp})$, obtained using the MAP23-based GPDs from the MMGPDs Collaboration~\cite{Goharipour:2025zsw} at $ \mu^2=4 $ GeV$ ^2 $. The logarithmic color scale represents the absolute transverse parton density
in units of $\mathrm{fm}^{-2}$. The labelled contours correspond to constant-density levels, while the white dashed curve denotes the RMS transverse impact parameter.}
\label{fig:qv_xb_2D}
\end{figure}

Figure~\ref{fig:qv_xb_2D} presents the results obtained for the two-dimensional distribution of pion valence partons in the $(x,b_{\perp})$ plane at $ \mu^2=4 $ GeV$ ^2 $. Through this representation, we would be able to study the correlation between the longitudinal momentum fraction and the transverse spatial distribution of partons inside the pion. The color scale allows the density to be examined over several orders of magnitude and make both the high-density central region and the suppression of the distribution at larger transverse distances visible. The labelled contours correspond to constant-density levels, while the white dashed curve denotes the RMS transverse impact parameter $ b_{\mathrm{rms}}(x) \equiv \sqrt{\langle b_\perp^2\rangle_x} $. Note also that densities below the lower limit of the displayed color scale are represented by the lowest color. As can be seen, there is a remarkable dependence of the transverse spatial distribution on the longitudinal momentum fraction. At relatively small values of $x$, the distribution extends over a relatively broad region of transverse space. However, as $x$ increases, the transverse distribution becomes gradually narrower, and the density is increasingly concentrated in the vicinity of the transverse center of momentum of the pion.

The behavior observed in Fig.~\ref{fig:qv_xb_2D} originates directly from
the $x$ dependence of the profile function in Eq.~(\ref{eq:Eq2}). At small $x$, the logarithmic contribution dominates for a positive nonzero value of $\alpha'$. So, $\langle b_{\perp}^{2}\rangle_x = 4 f_v^q(x)$ behaves as 
\begin{equation}
\label{eq:Eq10}
    \langle b_\perp^2\rangle_x \underset{x\to 0}{\sim}
    4\alpha'\ln\left(\frac{1}{x}\right)\,,
\end{equation}
in natural units. This logarithmic broadening  which is associated with the Regge-motivated contribution to the profile function is the responsible to the relatively large transverse spatial extent of partons carrying small longitudinal momentum fractions. In contrast, for large-$x$ values, $\langle b_{\perp}^{2}\rangle_x $ and the corresponding RMS transverse impact parameter $ b_{\mathrm{rms}}(x)$ exhibit the limiting behavior proportional to $ (1-x)^2 $ and $ (1-x) $, respectively. Thus, the transverse spatial extent of the active parton decreases approximately linearly with $1-x$
as $x$ approaches unity. Actually, when the active parton carries nearly all
of the longitudinal momentum of the pion, its transverse position becomes closer to the transverse center of momentum, provided that its transverse separation from the spectator system remains finite.

\begin{figure}[!tb]
    \centering
\includegraphics[scale=0.67]{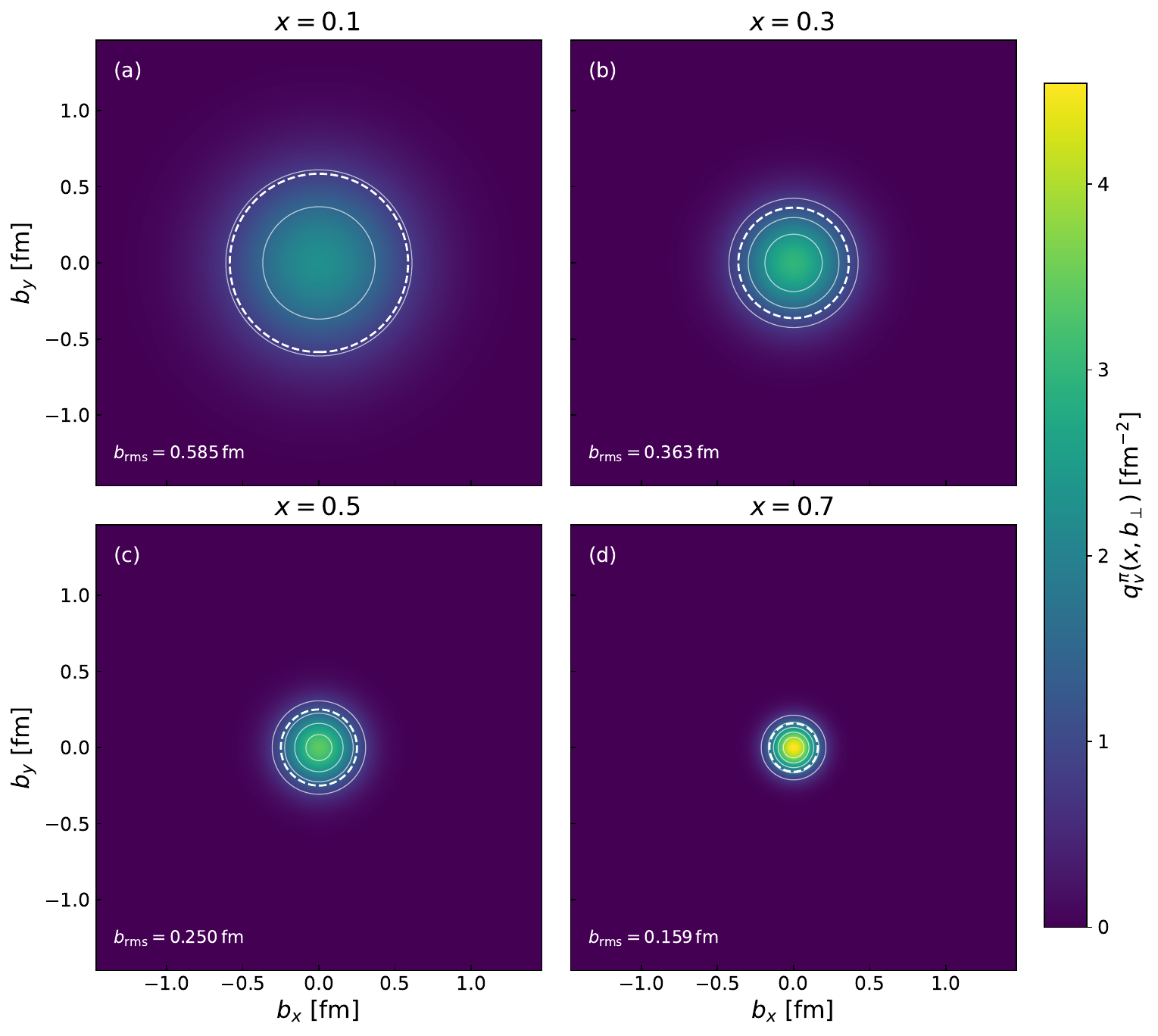}   
\caption{Two-dimensional representation of the IPD GPDs of the pion, $q_v^\pi(x,b_{\perp})$, obtained using the MAP23-based GPDs from the MMGPDs Collaboration~\cite{Goharipour:2025zsw} at $ \mu^2=4 $ GeV$ ^2 $. The logarithmic color scale represents the absolute transverse parton density
in units of $\mathrm{fm}^{-2}$. The labelled contours correspond to constant-density levels, while the white dashed curve denotes the RMS transverse impact parameter.}
\label{fig:qv_bb_2D}
\end{figure}

To further investigate the transverse spatial structure of the pion, in Fig.~\ref{fig:qv_bb_2D} we present $q_v^\pi(x,b_{\perp})$ in the
two-dimensional transverse coordinate plane at $ \mu^2=4 $ GeV$ ^2 $ and four representative values of the longitudinal momentum fraction, namely $x=0.1$, $0.3$, $0.5$, and $0.7$. In Cartesian transverse coordinates, Eq.~(\ref{eq:Eq7}) can be expressed as
\begin{equation}
\label{eq:Eq11}
    q_v^\pi(x,b_x,b_y)= \frac{{\cal F}_v^\pi(x)}{4\pi f(x)}
    \exp\left[-\frac{b_x^2+b_y^2}{4f(x)}\right]\,.
\end{equation}
In this way, the resulting distributions exhibit rotational symmetry around the transverse center of momentum, as expected for the unpolarized valence distribution of a spin-zero hadron. It should also be noted that the concentric contours reflect the dependence of the transverse density on the magnitude of the impact parameter rather than on its azimuthal orientation.

In contrast to the continuous representation in Fig.~\ref{fig:qv_xb_2D}, 
we can access direct spatial images of the transverse distribution at fixed longitudinal momentum fractions. through tomography plot of Fig.~\ref{fig:qv_bb_2D}. A common linear color scale is employed for all
four panels which allows a direct comparison of both the absolute magnitude of the transverse density and its spatial extent. At $x=0.1$, the
IPD GPD of pion exhibits a relatively broad transverse spatial extension, with an RMS impact parameter of approximately $b_{\mathrm{rms}}= 0.585~\mathrm{fm}$. The density decreases gradually with increasing distance from the transverse center of momentum so that at $x=0.3$ the distribution
becomes more localized with $b_{\mathrm{rms}}= 0.363~\mathrm{fm}$.
At larger $ x $ values, the transverse localization becomes even more pronounced so that, e.g., at $x=0.7$ the RMS transverse impact parameter decreases further to approximately $b_{\mathrm{rms}}= 0.159~\mathrm{fm}$.
Actually, from $x=0.1$ to $x=0.7$, the corresponding reduction in $ b_{\mathrm{rms}} $ is about $73\%$ which is equivalent to a decrease
by a factor of about $3.7$.

In addition to the reduction in transverse spatial extent, Fig.~\ref{fig:qv_bb_2D} reveals an increase in the central transverse density
\begin{equation}
\label{eq:Eq12}
    q_v^\pi(x,b_{\perp}=0)= \frac{{\cal F}_v^\pi(x)}{4\pi f_v^q(x)}\,,
\end{equation}
over the selected values of $x$. This behavior reflects the interplay
between the collinear valence pion PDF $ {\cal F}_v^\pi(x) $
and the decreasing profile function $ f_v^q(x) $.
As a consequence, the reduction in the transverse width concentrates the valence density within a smaller region around the transverse center of
momentum.  Nevertheless, the central density is not determined by the profile function alone, since its magnitude also depends on the
longitudinal valence parton distribution. Another important point should be noted is regarding the interpretation of the the dashed circles in Fig.~\ref{fig:qv_bb_2D}. Each dashed circle encloses approximately
$63.2\%$ of the normalized transverse valence distribution at the corresponding value of $x$. Therefore, the progressive reduction in the radii of these circles provides a direct visual and quantitative
measure of the increasing transverse localization
of the active parton.

\begin{figure}[!tb]
    \centering
\includegraphics[scale=0.72]{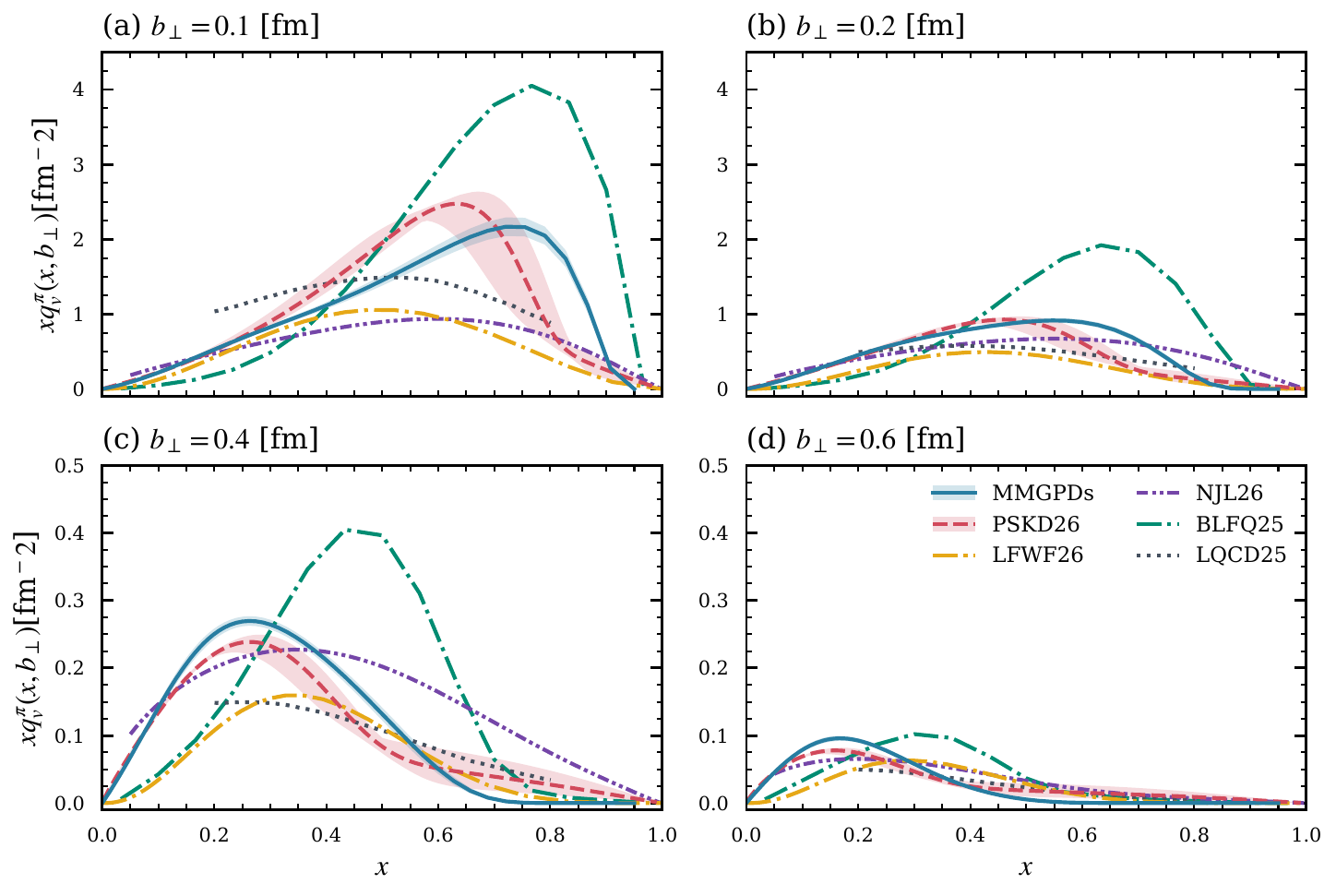}   
\caption{Comparison of the pion IPD GPDs $ xq_v(x,b_\perp) $, expressed in $ \mathrm{fm}^{-2} $, as functions of $ x $ at $ \mu^2=4 $ GeV$ ^2 $ and four representative values of the transverse impact parameter, $ b_\perp=0.1, 0.2, 0.4,$ and $ 0.6 $ fm from the MAP23-based MMGPDs determination~\cite{Goharipour:2025zsw} with PSKD26~\cite{Puhan:2026pkz}, LFWF23~\cite{Xu:2023bwv}, NJL26~\cite{Chandra:2026tzu}, BLFQ25~\cite{Lan:2025qio}, and LQCD25~\cite{Nematollahi:2024wrj} results. }
\label{fig:Pion_IPD_GPDs}
\end{figure}

It is also of interest to compare the results obtained from various theoretical and phenomenological studies for the pion tomography.
To this aim, in Fig.~\ref{fig:Pion_IPD_GPDs}, we compare our results for the $ x $-weighted pion IPD GPD, $ xq_v(x,b_\perp) $, labelled again as MMGPDs at $ \mu^2=4 $ GeV$ ^2 $ and four representative values of the transverse impact parameter, $ b_\perp=0.1, 0.2, 0.4,$ and $ 0.6 $ fm with the corresponding ones obtained from PSKD26~\cite{Puhan:2026pkz}, LFWF23~\cite{Xu:2023bwv}, NJL26~\cite{Chandra:2026tzu}, and BLFQ25~\cite{Lan:2025qio} as before, as well as the lattice QCD result taken from Ding \textit{et al.} analysis~\cite{Ding:2024saz} labelled as LQCD25. As can be seen, there are considerable differences between different approaches in both the magnitude and the $ x $ dependence of the impact-parameter distribution, especially at small transverse distances. At $ b_\perp=0.1 $ fm, MMGPDs shows a relatively broad distribution with a maximum around $ x\simeq 0.65 $. While the PSKD26 determination displays a similar behavior, its distribution has a somewhat larger maximum. BLFQ25 shows the largest deviation from the other groups, with a significant enhancement in the large-$x$ region. Finally, the NJL26 and LQCD25 results show a decreasing behavior with increasing $ x $ over their respective available kinematic ranges. These differences clearly indicate the sensitivity of the impact-parameter distributions to the corresponding GPDs, and hence, to the the underlying longitudinal and transverse structure of the pion. 

As expected, the magnitude of $ xq_v(x,b_\perp) $ decreases significantly, particularly at intermediate and large values of $ x $, with increasing $b_\perp$ which reflects the suppression of the partonic density at larger transverse distances. Moreover, the distributions become increasingly concentrated in the small-$ x $ region. Although the different approaches show a similar overall behavior, one can see noticeable differences in both the peak positions and magnitudes of the distributions. Overall, the results 
indicate the strong correlation between the longitudinal momentum carried by the active quark and its transverse spatial localization. To be more precise, partons carrying a large $ x $ tend to be localized closer to its transverse center of momentum, whereas partons carrying smaller $ x $ can populate a broader transverse region. Moreover, the differences observed between various theoretical and phenomenological determinations highlight the importance of further experimental and theoretical constraints on the pion GPDs, particularly on their correlated $ x $ and momentum-transfer dependence. This is necessary to achieving a more precise determination of the three-dimensional partonic structure of the pion.

\begin{figure}[!tb]
    \centering
\includegraphics[scale=0.65]{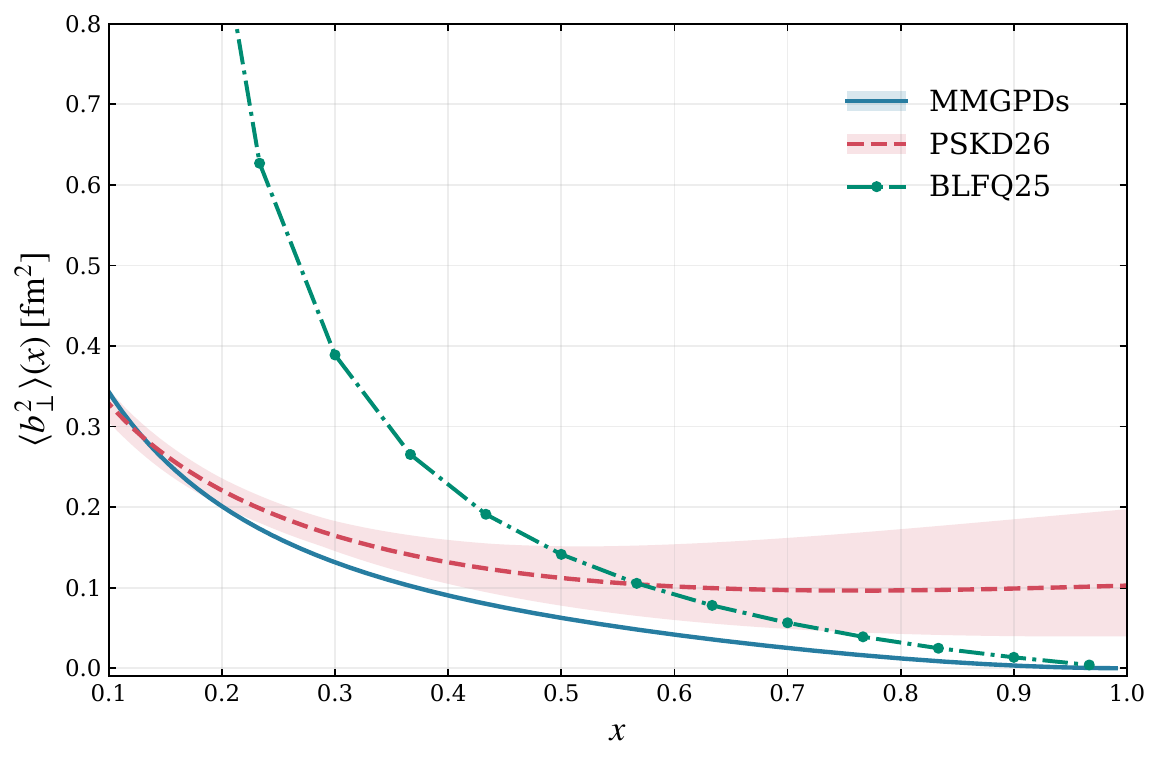}   
\caption{Comparison of the $ x $-dependent mean-square impact parameter, $\langle b_{\perp}^{2}\rangle_x$, as functions of $ x $, from the MAP23-based MMGPDs determination~\cite{Goharipour:2025zsw} with PSKD26~\cite{Puhan:2026pkz} and BLFQ25~\cite{Lan:2025qio}.}
\label{fig:Mean_squared_IP}
\end{figure}

As a final investigation in this section, we consider the $ x $-dependent mean-square impact parameter, $\langle b_{\perp}^{2}\rangle_x $, that provides a direct measure of the transverse spatial extent of the valence-quark distribution at a given longitudinal momentum fraction. 
As discussed earlier, within the exponential parametrization adopted in our analysis, this quantity is directly related to the profile function through
$ \langle b_{\perp}^{2}\rangle_x= 4 f_v^q(x) $. Therefore, it also provides a  means of investigating the physical implications of the momentum-transfer dependence of the pion GPDs. Figure~\ref{fig:Mean_squared_IP} compares the results obtained for $\langle b_{\perp}^{2}\rangle_x $ from MMGPDs with the corresponding ones from PSKD26 and BLFQ25. As can be seen, our MMGPDs prediction exhibits a pronounced and monotonic decrease with increasing $ x $ so that $\langle b_{\perp}^{2}\rangle_x $ decreases from approximately $ 0.34~\mathrm{fm}^{2} $ at $ x=0.1 $ to $ 0.06~\mathrm{fm}^{2} $ at $ x=0.5 $, and gradually approaches zero as $ x\to 1 $. This behavior indicates that 
that valence quarks carrying larger fractions of the pion longitudinal momentum are increasingly localized near its transverse center of momentum.
It is also consistent with the results presented in Fig.~\ref{fig:Pion_IPD_GPDs} where $ xq_v(x,b_\perp) $ is increasingly suppressed in the large-$ x $ region with increasing transverse distance.
Note that the uncertainty band associated with our results reflects the uncertainties of the fitted parameters entering the profile function which is so small in this case. 

PSKD26 and MMGPDs determinations show a relatively close agreement at small $x$. However, their predictions gradually separate toward larger values of $x$. In particular, the MMGPDs result continues to decrease toward zero, whereas the PSKD26 prediction exhibits a nearly flat behavior in the large-$x$ region. Note that although the uncertainty band of PSKD26 becomes increasingly broad toward large $x$, the MMGPDs prediction does not lie even inside this band at $x \gtrsim 0.2$. In contrast, the BLFQ25 prediction shows a considerably larger $\langle b_{\perp}^{2}\rangle_x $ than both phenomenological determinations in the small- and intermediate-$x$ regions. This indicates a more extended transverse distribution of valence quarks within this approach. Nevertheless, the BLFQ25 prediction decreases rapidly with increasing $x$ and becomes closer to our result in the large-$x$ region. Overall, differences observed in Fig.~\ref{fig:Mean_squared_IP}  highlight the sensitivity of $\langle b_{\perp}^{2}\rangle_x $  to the underlying $x$-dependent momentum-transfer behavior of the pion GPDs and emphasize the importance of obtaining further constraints on their transverse spatial structure.

%

\section{Pion Charge Radius}\label{sec:four} 

The electromagnetic charge radius of the pion is a fundamental observable characterizing its internal structure. Since the pion is the lightest bound state in QCD, its charge radius offers valuable insight into the underlying quark-gluon dynamics of QCD at low energies. The pion mean-square charge radius is directly related to the slope of its EMFF, $ F_\pi(t) $, at vanishing momentum transfer through
\begin{equation}
\label{eq:Eq12}
    \langle r_\pi^2 \rangle = 6 \left. \frac{dF_\pi(t)}{dt} \right|_{t=0}\,,
\end{equation}
where the normalization $ F_\pi(0)=1 $ follows from charge conservation.
Therefore, the pion charge radius, $r_\pi=\sqrt{\langle r_\pi^2\rangle}$, is sensitive to the behavior of the EMFF, especially at small values of $ t $. Its precise determination has motivated a wide variety of theoretical approaches~\cite{Yao:2024drm,Miramontes:2025vzb,Sultan:2024hep,Choi:2025rto,Nasibova:2025wnw,Puhan:2025pfs,Leao:2024agy,Xu:2023izo,Miramontes:2024fgo,deMelo:2014gea,Son:2024uet,Arifi:2024tix,Hutauruk:2018qku,Puhan:2025kzz,Zhang:2021uak,Shi:2020pqe,Zhang:2021mtn,Puhan:2025ibn,Gao:2021xsm,Sato:2026rda,Ahmad:2026plg,Raya:2021zrz,Deng:2026suw,Raya:2026gwg}, from chiral perturbation theory and dispersive methods to lattice QCD and continuum bound-state models, as well as experimental measurements~\cite{Cui:2021aee,Amendolia:1984nz,Dally:1982zk} and phenomenological analyses~\cite{Simula:2023ujs,Ananthanarayan:2017efc,RuizArriola:2024gwb,Kirk:2024oyl,Puhan:2026pkz,Herren:2026xfq,Puhan:2026grc}. In this section, we present our determination of the pion charge radius using the MAP23-based GPDs of the MMGPDs Collaboration~\cite{Goharipour:2025zsw} and compare it with results from a broad range of phenomenological, theoretical, and experimental studies.

Among the experimental determinations of the pion charge radius are those from Fermilab~\cite{Dally:1982zk} and CERN SPS~\cite{Amendolia:1984nz}. Both of which used elastic pion-electron scattering, but with a different pion bean energy (250 GeV at Fermilab and 300 GeV at CERN SPS). Pole fits to their respective spacelike EMFF data resulted in $ r_\pi=0.663 \pm 0.023 $ fm and $r_\pi=0.657 \mp 0.012 $ fm, respectively. Several phenomenological approaches have also been developed to determine the pion charge radius. For instance, a dispersive analysis of a data sample from electron-positron annihilation to $\pi^+\pi^-$ combined with a data sample from $\tau$ decay leaded to $r_\pi= 0.657 \pm 0.003$ fm~\cite{Ananthanarayan:2017efc}. Global dispersive fits based on the Dispersive Matrix method~\cite{Simula:2023ujs} yielded a somewhat larger value of $ r_\pi=0.703\pm0.027 $ fm. Furthermore, a conformal fit combining spacelike data from NA7 and JLab-$ F_\pi $ with timelike data from Belle and CLEO~\cite{Kirk:2024oyl} resulted in $ \langle r_\pi^2\rangle=0.460\pm0.006$ fm$ ^2$ at the nominal truncation order $N = 5$. 
A phenomenological analysis of pion GPDs by Puhan et al.~\cite{Puhan:2026pkz} yielded $ r_\pi = 0.6665 \pm 0.0046 $ fm, while their neural-network extraction of pion GPDs employing the combined elastic scattering data and lattice QCD calculations~\cite{Puhan:2026grc} leaded to $ r_\pi= 0.688$ fm and $ r_\pi= 0.687$ fm for the JAM21 and xFitter-based analysis, respectively. Our determination using the MAP23-based GPDs of the MMGPDs Collaboration yields $r_\pi=0.661 \pm 0.015$ fm which is in excellent agreement with the value of $ r_\pi=0.659 \pm 0.004 $ fm quoted by the Particle Data Group (PDG)~\cite{ParticleDataGroup:2026mpi}.

A wide range of theoretical approaches have been employed to calculate the pion charge radius, including lattice QCD, continuum QCD approaches based on the Dyson-Schwinger (DS) and Bethe-Salpeter (BS) equations, light-front models, holographic QCD, the NJL model combined with the BS equation, and nonlocal CQMs. Lattice QCD allows for the determination of the pion charge radius directly from quark and gluon fields. For instance, a $ z $-expansion fit to lattice data obtained on an ensemble at the physical pion mass~\cite{Gao:2021xsm} yielded $ \langle r_\pi^2\rangle=0.42\pm0.02 $  fm$^2$. However, a more recent study~\cite{Sato:2026rda}, in which several conventional model-dependent FF parametrizations, a method based on linear combinations of spatial moments, and two newly proposed auxiliary function methods have been investigated, obtained $ \langle r_\pi^2\rangle=0.374 \pm 0.004 $ fm$ ^2 $ on a lattice with a spatial extent of $L=64$ sites. It should be noted that the two lattice QCD studies were performed at different pion masses, which prevents a direct comparison of their results at the physical point. Within a unified continuum Schwinger method framework which incorporates a fully dressed, nonperturbative quark-photon vertex, two independent studies obtained $ r_\pi=0.67 $ fm~\cite{Yao:2024drm} and $ r_\pi=0.656 \pm 0.005$ fm~\cite{Miramontes:2025vzb}.  In contrast, a symmetry-preserving contact interaction model which incorporates fully dressed valence-quark contributions resulted in a considerably smaller value of $r_\pi=0.455 $ fm~\cite{Sultan:2024hep}.

Light-front approaches also exhibit significant differences in their predictions for the pion charge radius. A self-consistent light-front quark model based on the Bakamjian–Thomas construction yielded $ r_\pi=0.669 $ fm~\cite{Choi:2025rto}, while a light-front BS model employing constituent quark masses obtained from the quark-meson coupling model predicted $ r_\pi=0.73 $ fm in vacuum~\cite{deMelo:2014gea}. In contrary, a light-front approach using BS wave functions and a dressed GPD operator incorporating higher Fock-state effects through the NJL model yielded $ r_\pi = 0.59 $ fm~\cite{Shi:2020pqe}. These results indicate that the light-front predictions are sensitive to the specific model elements and the treatment of the pion's internal structure.

An alternative framework for describing nonperturbative QCD dynamics is Holographic QCD, inspired by the AdS/CFT correspondence, which maps non-perturbative QCD onto a gravitational theory in a higher-dimensional space.
A recent study employing a thermal soft-wall model~\cite{Nasibova:2025wnw} obtained vacuum values of $r_\pi=0.73 $ fm and $ 0.68 $ fm for pion decay constants of $ f_\pi=87 $ MeV and $ 93 $ MeV, respectively. Utilizing the NJL model combined with the BS equation, an analysis of the spacelike EMFF of the positively charged pion in vacuum leaded to $ r_\pi=0.629 $ fm~\cite{Hutauruk:2018qku}. In addition, a determination of the valence-quark GPDs of the positively charged pion within a nonlocal CQM, in which nonlocal interaction vertices provide ultraviolet regularization while preserving gauge invariance, resulted in $ r_\pi=0.544 $ fm~\cite{Son:2024uet}. Overall, comparing these theoretical methods indicates the strong sensitivity of the pion charge radius to the treatment of nonperturbative QCD dynamics, particularly the choice of truncation and regularization schemes and the approximations employed in describing the pion as a quark-antiquark bound state.

\begin{figure}[!tb]
    \centering
\includegraphics[scale=0.7]{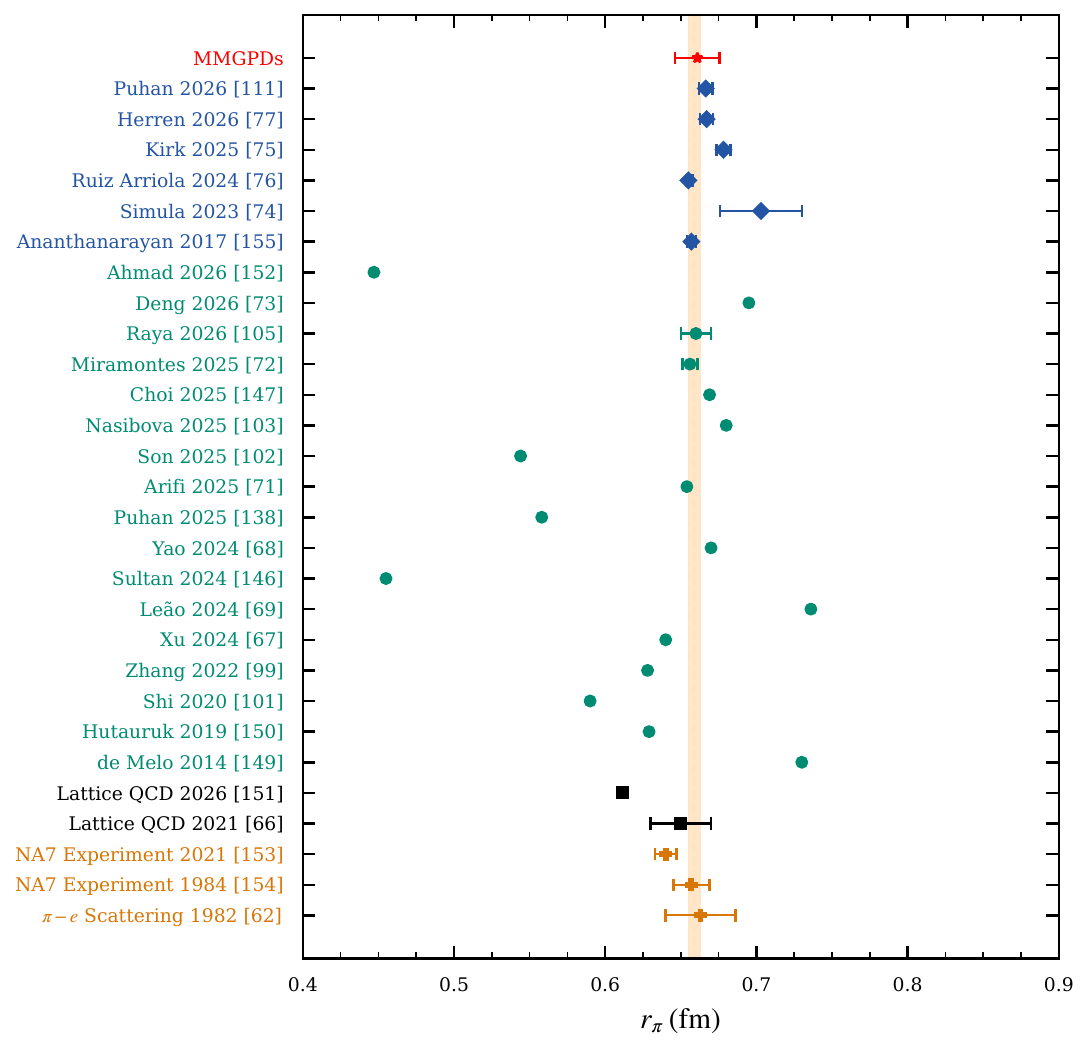}   
\caption{Comparison of the pion charge radius, $r_\pi$, obtained in the present work using the MAP23-based GPDs of the MMGPDs
Collaboration (red star), with phenomenological extractions
(blue diamonds), theoretical predictions (green circles),
lattice QCD calculations (black squares), and experimental
measurements (orange plus signs). The vertical shaded band
represents the PDG value, $r_\pi=0.659\pm0.004$ fm,
and its associated uncertainty~\cite{ParticleDataGroup:2026mpi}.
Horizontal error bars indicate the reported uncertainties,
where available.}
\label{fig:Charge_radius}
\end{figure}

We have presented a comprehensive comparison of our determination of the pion charge radius, obtained using the MAP23-based GPDs of the MMGPDs Collaboration (red star), with available phenomenological extractions (blue diamonds), theoretical predictions (green circles), lattice QCD calculations (black squares), and experimental measurements (orange plus signs) in Fig.~\ref{fig:Charge_radius}. Note that whenever multiple determinations from the same research group are available, preference is given to the most recent results. The corresponding uncertainties are also displayed whenever reported. For reference, the vertical band represents the PDG value and its associated uncertainty~\cite{ParticleDataGroup:2026mpi}.

As can be seen, our result is in excellent agreement with the PDG value and is consistent with several phenomenological extractions and experimental measurements within their quoted uncertainties. While most phenomenological determinations cluster around the PDG value, theoretical predictions exhibit a considerably broader spread. This clearly indicates the sensitivity of the pion charge radius to the underlying theoretical assumptions and the treatment of nonperturbative QCD dynamics. Nevertheless, several theoretical calculations, particularly those based on continuum QCD approaches, are in close agreement with our determination. The overall agreement of our result with the PDG value and independent phenomenological determinations provides further support for the ability of the MAP23-based pion GPDs to describe the electromagnetic structure of the pion in the low-momentum-transfer regime.

%

\section{Summary and conclusion}\label{sec:five}

In this work, we have presented a detailed phenomenological investigation of the three-dimensional partonic structure of the pion utilizing the zero-skewness GPDs obtained from our recent analysis within the MMGPDs Collaboration~\cite{Goharipour:2025zsw} which employed the MAP23 pion PDFs~\cite{Pasquini:2023aaf} as forward inputs. The particular emphasis was on the correlation between the longitudinal momentum and transverse spatial distributions of pion's valence quarks. An important aspect of the present work is the comprehensive and systematic comparison of our results with those obtained from a wide range of theoretical and phenomenological approaches. This proves an opportunity to assess the current understanding of pion tomography and identify the main differences among existing descriptions of its internal structure. 

By comparing the $ x $ dependence of the pion GPDs at different values of $ t $ taken from various groups, we showed that they have noticeable differences in the positions and magnitudes of their maxima, as well as in the rate at which the distributions are suppressed with increasing $ |t| $, though they exhibit qualitatively similar behavior. Since the $ t $ dependence of GPDs directly governs the transverse spatial distribution of partons inside the pion, the differences observed are particularly important for pion tomography. 

Then, we determined the IPD GPDs and presented tomographic maps of the pion in both the $ (x,b_\perp) $ and  $ (b_x,b_y) $ planes at $ \mu^2=4~\mathrm{GeV}^2$.  Our results reveal a pronounced correlation between the longitudinal momentum fraction carried by the active quark and its transverse position relative to the pion's transverse center of momentum. At small values of $ x $, valence quarks populate a relatively broad region of transverse space. However, as $ x $ increases, their distribution becomes progressively narrower and more concentrated around the transverse center of momentum. This leads to a significant suppression of the $ x$-weighted IPD GPDs in the intermediate- and large-$ x$ regions with increasing transverse distance, accompanied by a shift of their maxima toward smaller values of $ x$.
We also calculated the $ x$-dependent mean-square impact parameter, $\langle b_\perp^2\rangle_x $ and indicated that it exhibits logarithmic growth at small $ x$ and vanishes as $ (1-x)^2$ in the large-$ x$ limit which reflects the increasing localization of high-momentum quarks near the pion's transverse center of momentum.

One of the main findings of our comparative study is that there are significant quantitative differences in the predicted transverse spatial distributions, though there is an overall agreement among different descriptions of pion tomography. In particular, the comparison of the IPD GPDs shows considerable differences in both their magnitudes and their $ x$ dependence, especially at small transverse distances.
Moreover, although the MMGPDs and PSKD26~\cite{Puhan:2026pkz} phenomenological determinations of $ \langle b_\perp^2\rangle_x $ are relatively close at small $ x$, they exhibit different behavior at intermediate and large values of $ x$. To be more precise, while our determination decreases continuously toward zero as $ x$ goes to unity, the PSKD26 result becomes nearly flat in the large-$ x$ region. On the other hand, the BLFQ25~\cite{Lan:2025qio} prediction
shows a considerably broader transverse distribution at small and intermediate values of $ x$. However, its prediction approaches our determination at large $ x$.

Finally, we determined the pion charge radius from the slope of the pion EMFF at zero momentum transfer as $ r_\pi=0.661\pm0.015~\mathrm{fm} $ which is 
in excellent agreement with the PDG value $ r_\pi=0.659\pm0.004~\mathrm{fm} $~\cite{ParticleDataGroup:2026mpi}. We also performed a comprehensive comparison with available experimental measurements, phenomenological extractions, and predictions from a variety of theoretical frameworks, including the lattice QCD calculations. As a consequence, we found that most phenomenological determinations cluster around the PDG value. However, theoretical predictions exhibit a considerably broader spread which reflects their sensitivity to the treatment of nonperturbative QCD dynamics and the underlying assumptions concerning the pion's internal structure.

An important conclusion obtained from the present study is that a satisfactory description of the pion EMFF and charge radius does not necessarily imply a unique determination of its transverse partonic structure. Actually, different phenomenological approaches can lead to compatible values of the pion charge radius while, e.g., predicting significantly different $ x$ dependences of the mean-square impact parameter. This observation clearly indicates the importance of the complementary information provided by $ x$-dependent tomographic observables beyond that contained in EMFFs and their moments. Overall, the differences identified among various approaches emphasize the need for additional constraints on the simultaneous $ x$ and $ t $ dependence of pion GPDs. Future experimental measurements sensitive to pion GPDs as well as the improved phenomenological analyses, will be essential to reduce the remaining uncertainties and achieve a more complete understanding of the three-dimensional partonic structure of the pion.

%
\section*{ACKNOWLEDGEMENTS}

The authors thank Q.~Shi, H.~Dahiya, T.~Mart, J.~Lan, C.~Roberts, K.~Raya, and H.~Nematollahi for kindly providing their numerical results, which enabled the detailed comparisons presented in this work.
M.~Goharipour would like to acknowledge the Scientific and Technological Research Council of Türkiye (TÜBİTAK) for financial support under the 2221 - Fellowships for Visiting Scientists and Scientists on Sabbatical Leave Program. F.~Irani. is thankful to Iran National Science Foundation (INSF) for financial support provided for this research under Grant No. 40406911.

%

\bibliographystyle{apsrev4-1}
\bibliography{article}

\end{document}